\documentclass[prd,amsmath,amssymb,superscriptaddress,preprintnumbers,twocolumn,nofootinbib,10pt]{revtex4-1}
\usepackage{graphicx}
\usepackage{dcolumn}
\usepackage{bm}
\usepackage{amssymb}
\usepackage{latexsym}
\usepackage{booktabs}
\usepackage{amsmath}
\usepackage{multirow}
\usepackage{url}
\usepackage{footnote}
\usepackage{float}
\usepackage{threeparttable}
\usepackage[colorlinks=true, linkcolor=blue, citecolor=blue]{hyperref}
\usepackage[bottom]{footmisc}

\usepackage[normalem]{ulem}
\usepackage{color}
\usepackage{array}
\usepackage{enumerate}
\usepackage{adjustbox}

\usepackage{makecell}
\usepackage{diagbox}
\usepackage{epstopdf}
\usepackage{epsfig}
\usepackage{longtable}
\usepackage{supertabular}
\usepackage{algorithm}
\usepackage{pifont}
\usepackage{algorithmic}
\usepackage{changepage}
\usepackage{setspace}

\begin{document}

\title{Back to Positive Neutrino Mass at Higher $H_0$?}

\author{William Giar\`e}\email{giare@hawaii.edu}
\affiliation{Department of Physics \& Astronomy, University of Hawai‘i, Watanabe Hall, 2505 Correa Road, Honolulu, HI, 96822, USA}

\author{Tian-Nuo Li}\email{litiannuo@ucas.ac.cn}
\affiliation{School of Fundamental Physics and Mathematical Sciences, Hangzhou Institute for Advanced Study, UCAS, Hangzhou 310024, China}
\affiliation{Liaoning Key Laboratory of Cosmology and Astrophysics, College of Sciences, Northeastern University, Shenyang 110819, China}

\author{Eleonora Di Valentino}
\affiliation{School of Mathematical and Physical Sciences, University of Sheffield, Hounsfield Road, Sheffield S3 7RH, United Kingdom}

\author{Guo-Hong Du}
\affiliation{Liaoning Key Laboratory of Cosmology and Astrophysics, College of Sciences, Northeastern University, Shenyang 110819, China}

\author{Jeremy Sakstein} 
\affiliation{Department of Physics \& Astronomy, University of Hawai‘i, Watanabe Hall, 2505 Correa Road, Honolulu, HI, 96822, USA}

\author{\\Xin Zhang}
\affiliation{Liaoning Key Laboratory of Cosmology and Astrophysics, College of Sciences, Northeastern University, Shenyang 110819, China}
\affiliation{MOE Key Laboratory of Data Analytics and Optimization for Smart Industry, Northeastern University, Shenyang 110819, China}
\affiliation{National Frontiers Science Center for Industrial Intelligence and Systems Optimization, Northeastern University, Shenyang 110819, China}

\begin{abstract}
Recent cosmic microwave background (CMB) and DESI baryon acoustic oscillation measurements favor negative effective neutrino masses in $\Lambda$CDM, in tension with the lower mass bound from neutrino oscillations. We investigate whether two well-studied solutions to the Hubble tension, early dark energy (EDE) and a varying electron mass at recombination, can restore agreement with oscillation experiments. We find that, despite yielding comparable values of $H_0$ with the SH0ES calibration, the two mechanisms lead to markedly different neutrino mass constraints. When the electron mass varies, adding SH0ES shifts the preferred effective neutrino mass from below zero to above the lower bound for normal ordering, allowing masses compatible with either ordering. In EDE, the preferred effective mass remains negative. We trace this difference to how the CMB spectra respond to increasing neutrino mass. Earlier recombination allows the acoustic and diffusion angular scales to be preserved simultaneously. In EDE, the diffusion scale shifts at fixed acoustic angle, while changes in the relative amplitudes of temperature and polarization anisotropies and reduced lensing smoothing of the acoustic peaks worsen the fit at high multipoles. We find a Gaussian-equivalent joint tension with SH0ES and the normal-ordering lower bound of $3.5\sigma$ in EDE and $2.6$--$2.8\sigma$ when the electron mass varies.
\end{abstract}
\maketitle

\section{Introduction}

In flat $\Lambda$CDM, baryon acoustic oscillation (BAO) measurements from the Dark Energy Spectroscopic Instrument (DESI)~\cite{DESI:2025zgx,DESI:2025gwf} favor a lower matter fraction $\Omega_{\rm m}$~\cite{Ye:2025ark} and a larger $r_{\rm d}h$ than those inferred from cosmic microwave background (CMB) data~\cite{Planck:2018nkj,Planck:2018vyg,ACT:2025fju,AtacamaCosmologyTelescope:2025blo,SPT-3G:2025bzu}.

This disagreement has direct implications for cosmological neutrino-mass bounds~\citep{Du:2024pai,Jiang:2024viw,Loverde:2024nfi,Capozzi:2025wyn,Lynch:2025ine,RoyChoudhury:2025dhe,Jhaveri:2025neg,Du:2025xes,Sharma:2025iux}. At fixed physical baryon and cold dark matter densities, increasing $\sum m_\nu$ raises the matter density at late times. Preserving the CMB acoustic scale then favors a lower $H_0$, a higher $\Omega_{\rm m}$, and a smaller $r_{\rm d}h$. This shifts the CMB constraints away from the region preferred by DESI, pulling the joint fit toward smaller neutrino masses~\cite{Du:2024pai,Jiang:2024viw,Loverde:2024nfi,DESI:2025zgx}.\footnote{Neutrino free streaming also suppresses the growth of structure and reduces CMB lensing power so that a preference for enhanced lensing in some CMB likelihoods~\cite{Planck:2013pxb,DiValentino:2013mt,Planck:2015fie,Addison:2015wyg,Planck:2016tof,Renzi:2017cbg,DiValentino:2017rcr,Planck:2018vyg,DiValentino:2019qzk,Addison:2023fqc} can reinforce the geometric pull toward smaller masses~\cite{Specogna:2024euz,Capozzi:2025wyn}.}

The resulting upper limits lie below the minimum mass sum of about $0.10$~eV required by oscillation experiments for inverted ordering (IO) and approach the corresponding minimum of $0.059$~eV for normal ordering (NO)~\cite{Jiang:2024viw,Esteban:2024eli,DESI:2025zgx,Elbers:2025vlz}. The pull toward unphysical masses becomes even more apparent when the analysis is extended to include negative effective neutrino mass values. In several such analyses, the marginalized posterior for the total effective neutrino mass peaks below zero, with most of the posterior probability in the negative region~\cite{Craig:2024tky,Green:2024xbb,Elbers:2024sha,Naredo-Tuero:2024sgf,Loverde:2024nfi,Elbers:2025vlz,Graham:2025dqn,Pulido-Hernandez:2026hcs,Yang:2026yaq,Kibris:2026cqq,Yang:2026qon,Li:2026mbh}.

Late-time dark energy (DE) extensions, including models with a time-dependent equation of state and dark sector interactions, can reconcile the CMB acoustic scale with BAO distances at larger neutrino masses~\cite{Elbers:2024sha,Loverde:2024nfi,DESI:2025zgx,DESI:2025fii,RoyChoudhury:2025dhe,Giare:2025ath,Du:2025xes,Pulido-Hernandez:2026hcs,Yang:2026yaq,Weiner:2026sfm,Kibris:2026cqq,Giare:2026oti,Li:2026mbh}, bringing them into agreement with the lower limits from oscillation experiments. When the effective neutrino mass is allowed to take either sign, these extensions can also substantially increase the posterior probability of positive masses relative to $\Lambda$CDM. However, the marginalized posteriors usually still peak at negative values. Most importantly, the additional freedom in the late-time expansion history generally does little to alleviate the Hubble tension~\cite{Guo:2018ans,Vagnozzi:2019ezj,Verde:2019ivm,DiValentino:2020zio,DiValentino:2021izs,Perivolaropoulos:2021jda,Schoneberg:2021qvd,Shah:2021onj,Abdalla:2022yfr,DiValentino:2022fjm,Kamionkowski:2022pkx,Hu:2023jqc,Giare:2023xoc,Vagnozzi:2023nrq,Verde:2023lmm,Giare:2024smz,Wang:2024dka,DiValentino:2024yew,Pang:2025lvh,CosmoVerseNetwork:2025alb,Pedrotti:2025ccw,Ong:2025cwv,Li:2026xaz,Cai:2026swf,Li:2026asg,Zhang:2026zbs}. Many such models even shift the inferred $H_0$ below its $\Lambda$CDM value, increasing the discrepancy with the local distance ladder~\cite{H0DN:2025lyy}.\footnote{In the Chevallier-Polarski-Linder~\cite{Chevallier:2000qy,Linder:2002et} (CPL) parametrization of dynamical DE, the increased tension with SH0ES is more than offset by the improved agreement with neutrino oscillations, reducing the joint tension from $5.2\sigma$ in $\Lambda$CDM to $4.6\sigma$. In IDE, the joint tension remains essentially unchanged at $5.2\sigma$ (see Appendix~\ref{app:late_time}).}

Reconciling the higher $H_0$ inferred from the SH0ES-calibrated supernova distance ladder with the lower value inferred from the CMB-calibrated BAO inverse distance ladder generally calls for a smaller sound horizon at the baryon drag epoch, $r_{\rm d}$. Several early-time mechanisms have been proposed to reduce $r_{\rm d}$ by modifying the physics before or during recombination~\cite{Poulin:2018cxd,Agrawal:2019lmo,Lin:2019qug,Smith:2019ihp,Ye:2020btb,Braglia:2020bym,Ye:2020oix,Lee:2022gzh,Poulin:2023lkg,Yin:2026gss,Bella:2026zuk,Du:2026qtq,Wang:2026xws}. In early dark energy (EDE) models~\cite{Kamionkowski:2022pkx,Poulin:2023lkg}, for example, a scalar field contributes to the energy density around matter-radiation equality, increasing the expansion rate and leaving less time for sound waves to propagate~\cite{Poulin:2018cxd,Smith:2019ihp,Niedermann:2019olb,Schoneberg:2021qvd,Ye:2021iwa,Poulin:2021bjr,Niedermann:2021vgd,Niedermann:2023ssr,Vagnozzi:2023nrq,Efstathiou:2023fbn,Giare:2024akf,Giare:2024syw,Poulin:2024ken,Kochappan:2024jyf,Simon:2024jmu,Smith:2025zsg,Poulin:2025nfb,Jhaveri:2026bla,Bella:2026zuk,Carloni:2026yut,Giare:2026gdn}. A larger electron mass at recombination instead increases atomic binding energies and reduces the Thomson scattering cross section, shifting recombination to higher redshift and reducing $r_{\rm d}$~\cite{Hart:2017ndk,Hart:2019dxi,Sekiguchi:2020teg,Sekiguchi:2020igz,Schoneberg:2021qvd,Hart:2021kad,Lee:2022gzh,Greene:2023cro,Chluba:2023xqj,Khalife:2023qbu,Greene:2024qis,Baryakhtar:2024rky,Seto:2024cgo,Lynch:2024hzh,Toda:2024ncp,Schoneberg:2024ynd,Loverde:2024nfi,Toda:2024uff,Racco:2024lbu,Smith:2025zsg,Toda:2025kcq,Wang:2025dzn,GarciaEscudero:2025lef,Smith:2025icl,Smith:2025uaq,Garramone:2026evc,Weiner:2026sfm,Lee:2026hlo,Schoneberg:2026eys,Schoneberg:2026vaf}.\footnote{Possible theoretical realizations include models with a dynamical electron mass or interactions with the dark sector~\cite{Barrow:2005qf,Solomon:2022qqf,Hoshiya:2022ady}, ultralight scalars and axio-dilaton cosmologies~\cite{Smith:2024ayu,Baryakhtar:2025uxs,Smith:2025uaq}, and models featuring a time-varying Higgs vacuum expectation value~\cite{Kujat:1999rk,Yoo:2002vw,Fung:2021wbz,Fung:2021fcj,Luu:2021yhl}.}

Recent analyses have shown that varying the electron mass at recombination opens a geometric degeneracy along which both $H_0$ and the neutrino mass can increase while preserving the primary CMB anisotropies~\cite{Loverde:2024nfi,Schoneberg:2026vaf}. A recent comparison found substantially weaker upper bounds on the neutrino mass in this scenario than in EDE~\cite{Schoneberg:2026vaf}, while a parallel, independent analysis~\cite{Cheng:2026prep} investigates how this degeneracy affects the evidence for a nonzero neutrino mass across different datasets and CMB likelihoods. The latter finds that a varying electron mass can simultaneously alleviate the Hubble and neutrino-mass tensions, with the inclusion of the local $H_0$ measurement favoring nonzero neutrino masses. Both studies restrict the neutrino mass to nonnegative values, leaving open whether the mechanism that raises $H_0$ can also reverse the cosmological preference for negative effective neutrino masses.

In this work, we investigate whether these early-time mechanisms can also alleviate the preference for negative effective neutrino masses and the tension with oscillation experiments. We find that adding the SH0ES calibration shifts the preferred effective neutrino mass to positive values in models with a varying electron mass, while it remains negative in EDE. We also show that the two mechanisms differ in how well they preserve the CMB spectra as the effective neutrino mass increases. In models with a varying electron mass, earlier recombination reduces the sound horizon and the photon diffusion length by nearly the same fraction, leaving both angular scales unchanged. In EDE, positive neutrino masses favor a larger EDE fraction. The sound horizon then decreases by a larger fraction than the diffusion length, increasing the angular diffusion scale at fixed $\theta_s$. We further identify reduced lensing smoothing of the acoustic peaks and changes in the relative amplitudes of temperature and polarization anisotropies as two important contributions to the larger CMB penalty for positive neutrino masses in EDE. We assess the joint tension with the local distance-ladder measurement and the lower mass limit from neutrino oscillations. In EDE, we find a Gaussian-equivalent joint tension of $3.5\sigma$, which reduces to $2.6$--$2.8\sigma$ in models with a varying electron mass. Our results show that assessing the two tensions jointly can change which early-time solution to the Hubble tension performs best.

This work is organized as follows. In Sec.~\ref{sec2}, we briefly introduce the models considered in this work, along with the cosmological data utilized in the analysis. In Sec.~\ref{sec3}, we report and discuss the resulting constraints. The conclusion is given in Sec.~\ref{sec4}.

\section{Methodology and data}\label{sec2}

We compare two early-time extensions of flat $\Lambda$CDM, axion-like EDE and a varying electron mass at recombination.

For EDE, we use a canonical scalar field with potential $V(\phi)=m^2f^2[1-\cos(\phi/f)]^3$~\cite{Poulin:2018cxd,Smith:2019ihp}. We sample the peak fractional energy density $f_{\rm EDE}$, the redshift $z_{\rm c}$ at which it is reached, and the initial field displacement $\theta_{\rm i}=\phi_{\rm i}/f$. 

In the varying-electron-mass models, we consider both a spatially flat FRW geometry and one in which $\Omega_k$ is allowed to vary. As discussed in Refs.~\cite{Sekiguchi:2020teg,Schoneberg:2021qvd,Khalife:2023qbu,Schoneberg:2024ynd,Schoneberg:2026vaf}, this additional geometric freedom can further alleviate the Hubble tension by accommodating the shorter distance to last scattering required by earlier recombination. In both cases, we sample $R_{\rm e}\equiv m_{\rm e}/m_{{\rm e},0}$, where $m_{{\rm e},0}$ is the present-day laboratory value. We use a modified \texttt{HyRec-2}~\cite{Lee:2020obi} to account for the electron-mass dependence of the atomic rates and include the corresponding changes in Thomson scattering and Compton thermal coupling~\cite{Hart:2017ndk,Hart:2019dxi,Lee:2020obi,Wang:2025dzn}.

For each extension, we separately consider a physical neutrino mass sum $\sum m_\nu\geq 0$ and an effective mass sum $\sum m_{\nu,{\rm eff}}$ that can take either sign~\cite{Elbers:2024sha,Elbers:2025vlz}. Positive values recover the standard massive-neutrino evolution. For negative effective masses, we reverse the sign of the massive neutrino contribution to the background and perturbed stress--energy tensor and increase the massless neutrino contribution to keep $N_{\rm eff}=3.044$ in the relativistic limit. This ensures that changing the sign of the effective neutrino mass does not alter the pre-recombination expansion rate in the relativistic limit.\footnote{Since the massive neutrino species contributes to the radiation density even as its mass approaches zero, reversing the sign of its contribution without compensation would introduce an unphysical discontinuity in the expansion rate at zero effective mass.}

We compute the background evolution and linear perturbations with a modified version of \texttt{CAMB}~\cite{Lewis:1999bs} and explore the parameter space of each model using Markov chain Monte Carlo sampling with \texttt{Cobaya}~\cite{Torrado:2020dgo}. The priors are listed in Table~\ref{tab:cosmo_priors}. We assess chain convergence using the Gelman--Rubin statistic $R$~\cite{Gelman:1992zz} and require $R-1<0.02$. We analyze the chains with \texttt{GetDist}~\cite{Lewis:2019xzd}.

\begin{table}[t!]
\centering
\renewcommand{\arraystretch}{1.2}
\begin{tabular}{@{}l@{\hspace{0.5cm}}l@{\hspace{0.5cm}}l@{}}
\hline\hline
 & Parameter & Prior \\
\hline
Common & $\Omega_{\rm b}h^2$ & $[0.005,\,0.1]$ \\
            & $\Omega_{\rm c}h^2$ & $[0.001,\,0.99]$ \\
            & $H_0$ [$\mathrm{km\,s^{-1}\,Mpc^{-1}}$] & $[20,\,100]$ \\
            & $\tau$ & $[0.01,\,0.8]$ \\
            & $\ln(10^{10}A_{\rm s})$ & $[1.61,\,3.91]$ \\
            & $n_{\rm s}$ & $[0.8,\,1.2]$ \\
            & $\sum m_\nu$ [$\mathrm{eV}$] & $[0,\,5]$ \\
            & $\sum m_{\nu,{\rm eff}}$ [$\mathrm{eV}$] & $[-5,\,5]$ \\
EDE & $f_{\rm EDE}$ & $[0,\,0.9]$ \\
   & $\log_{10}z_{\rm c}$ & $[3,\,4.3]$ \\
   & $\theta_{\rm i}$ & $[0.01,\,3.14]$ \\
$\Lambda$CDM+$m_{\rm e}$ (+$\Omega_k$) & $R_{\rm e}$ & $[0.8,\,1.2]$ \\
                                  & $\Omega_k$ & $[-0.5,\,0.5]$ \\
\hline\hline
\end{tabular}
\caption{Uniform priors on the sampled cosmological parameters. \label{tab:cosmo_priors}}
\end{table}

Our baseline dataset combines CMB-SPA\footnote{The CMB-SPA combination uses Planck together with the high-multipole temperature and polarization spectra from ACT DR6 and SPT-3G~\cite{ACT:2025fju,AtacamaCosmologyTelescope:2025blo,SPT-3G:2025bzu}. To reduce overlap in the primary CMB modes, we restrict \texttt{Plik lite} to $\ell<1000$ for TT and $\ell<600$ for TE and EE. At low multipoles, we use the Planck \texttt{Commander} TT and \texttt{SimAll} EE likelihoods~\cite{Planck:2018vyg}. We also include the joint Planck, ACT and SPT-3G CMB lensing likelihood~\cite{Carron:2022eyg,ACT:2023dou,ACT:2023kun,ACT:2025qjh}.} with DESI DR2 BAO~\cite{DESI:2025zgx} and Pantheon+ supernovae~\cite{Brout:2022vxf}. To isolate the effect of the local distance calibration, we consider two data combinations. First, we combine CMB-SPA, DESI and uncalibrated Pantheon+ and denote this combination by $\mathcal{D}$. Second, we replace the uncalibrated Pantheon+ likelihood with the joint Pantheon+--SH0ES likelihood~\cite{Riess:2021jrx}, keeping the CMB and BAO data unchanged, and denote the resulting combination by $\mathcal{D}+\mathrm{SH0ES}$. For both datasets, we also construct the profile likelihood for $\sum m_{\nu,{\rm eff}}$ by fixing the mass at each point on the grid and reoptimizing the remaining cosmological and nuisance parameters. At each mass, we report the lowest $\chi^2$ reached relative to the minimum over the sampled profile.

To quantify the joint tension with SH0ES and neutrino oscillations in the $(H_0,\sum m_{\nu,{\rm eff}})$ plane, we approximate the posterior from $\mathcal{D}$ by a bivariate Gaussian with means $\bar H_0$ and $\bar m$ for the Hubble constant and the effective neutrino mass sum, respectively. For SH0ES, we adopt a Gaussian constraint $H_{0,{\rm SH0ES}}=73\pm1$~km/s/Mpc. We add the SH0ES variance to the $H_0$ diagonal entry of the posterior covariance matrix to obtain $C_{\rm tot}$ and compute the minimum squared Mahalanobis distance
\begin{equation}
Q=\min_{m\geq m_{\min}}\Delta(m)^T C_{\rm tot}^{-1}\Delta(m),
\end{equation}
where $\Delta(m)=(H_{0,{\rm SH0ES}}-\bar H_0,\,m-\bar m)^T$ and $m_{\min}=0.059$~eV is the lower bound from neutrino oscillations for normal ordering. To calibrate $Q$, we consider the case in which the true mass sum lies at $m_{\min}$. Before imposing the bound, the mass that minimizes the distance fluctuates symmetrically about $m_{\min}$. In half of the realizations, it falls above the bound, so only the $H_0$ discrepancy contributes to $Q$. In the other half, it falls below the bound, and the minimum is attained at $m_{\min}$. The displacement in mass then contributes a second independent squared Gaussian residual after accounting for its covariance with $H_0$. These two cases give one and two degrees of freedom, respectively, with equal weight. We compute the upper-tail probability $p$ from the resulting boundary distribution, $\tfrac12\chi^2_1+\tfrac12\chi^2_2$, and report the two-sided Gaussian-equivalent significance $T=\Phi^{-1}(1-p/2)$, where $\Phi$ is the standard normal cumulative distribution function.

\section{Results and Discussion}\label{sec3}

\begin{table*}[t]
\centering
\small
\renewcommand{\arraystretch}{1.5}
\begin{tabular*}{\textwidth}{@{\extracolsep{\fill}}lcc@{\hspace{1.8em}}cc@{}}
\hline\hline
& \multicolumn{2}{c}{Physical mass $\Sigma=\sum m_\nu$}
& \multicolumn{2}{c}{Effective mass $\Sigma=\sum m_\nu^{\mathrm{eff}}$} \\
\cline{2-3}\cline{4-5}
Parameter
& $\mathcal{D}$ & $\mathcal{D}+\mathrm{SH0ES}$
& $\mathcal{D}$ & $\mathcal{D}+\mathrm{SH0ES}$ \\
\hline\hline
\multicolumn{5}{l}{\boldmath$\Lambda$\textbf{CDM}} \\
\hline
$\Sigma$ [eV]
& $<0.0546$ & $<0.0372$
& $-0.044^{+0.032}_{-0.041}$ & $-0.075^{+0.029}_{-0.033}$ \\
$P(\Sigma>0.059\,\mathrm{eV})$ [\%]
& $3.5$ & $0.35$ & $0.62$ & $0.003$ \\
$H_0$ [km/s/Mpc]
& $68.36\pm0.27$ & $68.69\pm0.26$
& $68.66\pm0.32$ & $69.10\pm0.29$ \\
\hline\hline
\multicolumn{5}{l}{\textbf{EDE}} \\
\hline
$\Sigma$ [eV]
& $<0.0643$ & $<0.0847$
& $-0.038^{+0.034}_{-0.042}$ & $-0.024^{+0.037}_{-0.047}$ \\
$P(\Sigma>0.059\,\mathrm{eV})$ [\%]
& $7.6$ & $15.9$ & $0.62$ & $3.6$ \\
$H_0$ [km/s/Mpc]
& $69.50^{+0.57}_{-1.2}$ & $71.86\pm0.74$
& $69.51^{+0.45}_{-0.91}$ & $71.83\pm0.73$ \\
$f_{\mathrm{EDE}}$
& $<0.0956$ & $0.112\pm0.022$
& $<0.0689$ & $0.103^{+0.025}_{-0.022}$ \\
\hline\hline
\multicolumn{5}{l}{\boldmath$\Lambda$\textbf{CDM}$+m_e$} \\
\hline
$\Sigma$ [eV]
& $<0.153$ & $<0.259$
& $-0.003^{+0.047}_{-0.069}$ & $0.100^{+0.082}_{-0.095}$ \\
$P(\Sigma>0.059\,\mathrm{eV})$ [\%]
& $41.2$ & $77.5$ & $14.6$ & $67.0$ \\
$H_0$ [km/s/Mpc]
& $69.67\pm0.74$ & $71.24\pm0.64$
& $69.32\pm0.76$ & $71.14\pm0.69$ \\
$m_e^{\mathrm{rec}}/m_e^{\mathrm{today}}$
& $1.0109^{+0.0050}_{-0.0067}$ & $1.0233^{+0.0058}_{-0.0071}$
& $1.0062\pm0.0066$ & $1.0218^{+0.0068}_{-0.0078}$ \\
\hline\hline
\multicolumn{5}{l}{\boldmath$\Lambda$\textbf{CDM}$+m_e+\Omega_K$} \\
\hline
$\Sigma$ [eV]
& $<0.146$ & $<0.265$
& $-0.135^{+0.093}_{-0.11}$ & $0.109\pm0.090$ \\
$P(\Sigma>0.059\,\mathrm{eV})$ [\%]
& $35.0$ & $81.5$ & $3.6$ & $71.2$ \\
$H_0$ [km/s/Mpc]
& $69.5^{+1.0}_{-1.2}$ & $72.17\pm0.81$
& $67.5^{+1.4}_{-1.5}$ & $72.14\pm0.87$ \\
$m_e^{\mathrm{rec}}/m_e^{\mathrm{today}}$
& $1.009^{+0.010}_{-0.012}$ & $1.0357\pm0.0092$
& $0.984\pm0.016$ & $1.035\pm0.010$ \\
$\Omega_K$
& $0.0006\pm0.0025$ & $-0.0038\pm0.0020$
& $0.0030\pm0.0030$ & $-0.0039\pm0.0021$ \\
\hline\hline
\end{tabular*}
\caption{Marginalized constraints on the neutrino mass sum, $H_0$,
and the model parameters, with and without the SH0ES calibration.
The baseline dataset $\mathcal{D}$ combines CMB, DESI, and Pantheon+.
In each column, $\Sigma$ denotes the physical or signed effective mass
sum indicated in the heading. $P(\Sigma>0.059\,\mathrm{eV})$ gives
the percentage of the posterior above the lower mass bound from
neutrino oscillations for normal ordering. Two-sided intervals are
quoted at $68\%$ and upper limits at $95\%$.}
\label{tab:neutrino_mass_comparison}
\end{table*}

\begin{figure}
    \centering
    \includegraphics[width=\columnwidth]{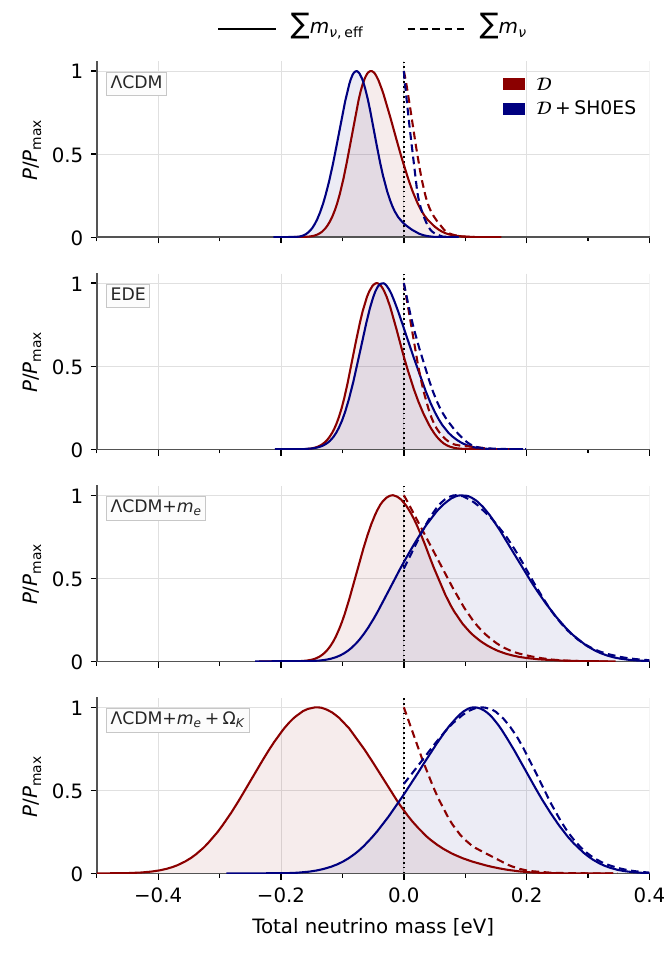}
    \caption{Marginalized posteriors for the physical and effective total neutrino mass in $\Lambda$CDM, EDE, and the flat and curved varying-electron-mass models.}
    \label{fig:1D}
\end{figure}

\begin{figure}
    \centering
    \includegraphics[width=\columnwidth]{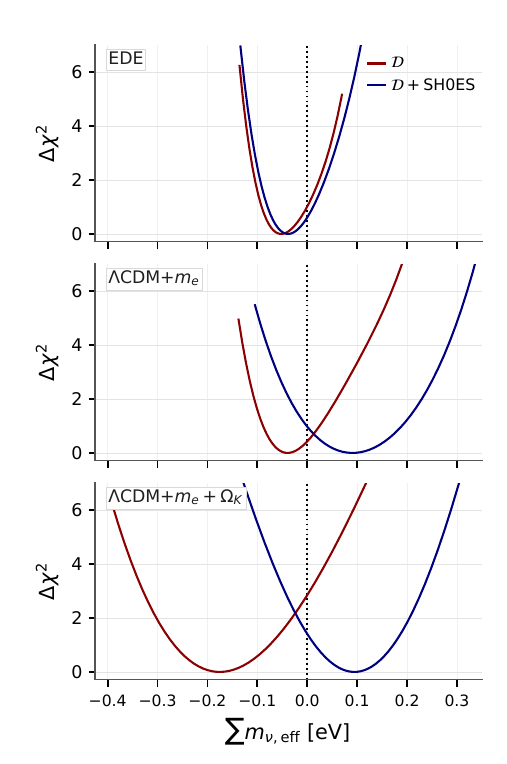}
    \caption{Profile likelihoods for the effective total neutrino mass in EDE and the flat and curved varying-electron-mass models, with and without the SH0ES calibration.}
    \label{fig:profile}
\end{figure}

\begin{figure*}
    \centering
    \includegraphics[width=\linewidth]{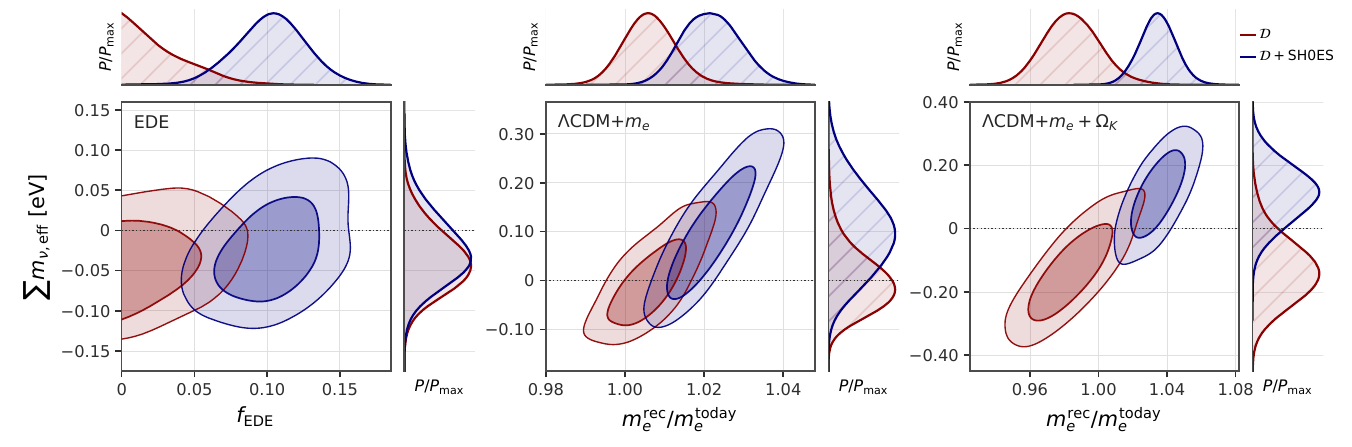}
    \caption{One- and two-dimensional posteriors for the effective total neutrino mass and the EDE fraction $f_{\rm EDE}$ (left panel) and for the effective total neutrino mass and $m_e^{\rm rec}/m_e^{\rm today}$ in the flat and curved varying-electron-mass models (middle and right panels, respectively), with and without the SH0ES calibration.}
    \label{fig:2D}
\end{figure*}

\begin{figure}
    \centering
    \includegraphics[width=\columnwidth]{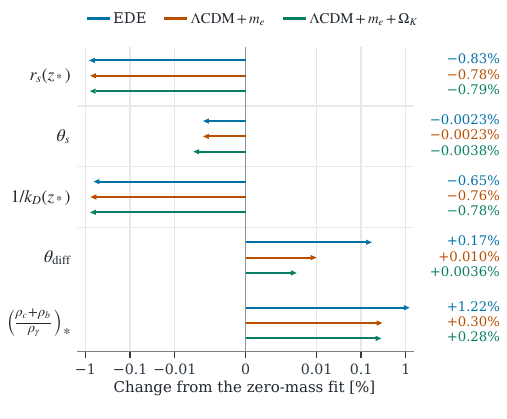}
    \caption{Percentage changes in the sound horizon $r_s$, the photon diffusion length $1/k_D$, their angular scales $\theta_s$ and $\theta_{\rm diff}$, and the matter-to-photon density ratio at last scattering, $\left[(\rho_c+\rho_b)/\rho_\gamma\right]_*$. For each model, we compare the fits at $\sum m_{\nu}^{\rm eff}=0$ and $\sum m_{\nu}^{\rm eff}\simeq+0.10$~eV, both including the SH0ES calibration.}
    \label{fig:CMB_scales}
\end{figure}

We summarize the main results in Table~\ref{tab:neutrino_mass_comparison}
and show the one-dimensional marginalized posteriors for the physical and effective neutrino masses in Fig.~\ref{fig:1D}. 

In $\Lambda$CDM, adding the SH0ES calibration tightens the $95\%$ upper bound on the physical neutrino mass from $\sum m_\nu < 0.0546$~eV to $\sum m_\nu < 0.0372$~eV, pushing it further below the NO lower bound $\sum m_\nu \gtrsim 0.059$~eV from neutrino oscillations. In contrast, we find that in EDE the upper bound relaxes from $\sum m_\nu < 0.0643$~eV to $\sum m_\nu < 0.0847$~eV, while in $\Lambda$CDM$+m_e$ it relaxes from $\sum m_\nu < 0.153$~eV to $\sum m_\nu < 0.259$~eV. Allowing spatial curvature in the varying-electron-mass model gives a similar upper bound, $\sum m_\nu < 0.265$~eV. All three early-time extensions yield comparable constraints on $H_0$ with SH0ES ($71.86\pm0.74$, $71.24\pm0.64$, and $72.17\pm0.81$~km/s/Mpc, respectively), yet their mass bounds differ by a factor of three, in agreement with previous findings~\cite{Khalife:2023qbu,Loverde:2024nfi,Schoneberg:2026vaf}.

When the effective neutrino mass is allowed to take either sign, the SH0ES calibration shifts the $\Lambda$CDM posterior further toward negative masses (see Fig.~\ref{fig:1D}). In EDE, we find that the posterior shifts slightly in the opposite direction but still peaks below zero, while in the varying-electron-mass models, adding SH0ES shifts the posterior into the positive mass region. Interestingly, without SH0ES, allowing spatial curvature broadens the effective neutrino mass posterior and shifts its mean from $-0.003$ to $-0.135$~eV. Once the calibration is included, however, the two geometries yield remarkably similar constraints, with mean effective masses of $0.100$ and $0.109$~eV in the flat and curved models, respectively. The preference for positive masses with SH0ES is therefore robust to relaxing the assumption of spatial flatness. In these two models, $67.0\%$ and $71.2\%$ of the respective posteriors lie above the oscillation lower bound, compared with $3.6\%$ in EDE.

The mass profiles in Fig.~\ref{fig:profile} show the same trend.
Without SH0ES, all three models reach their lowest $\chi^2$ at
negative effective mass. Adding the SH0ES calibration shifts the EDE minimum only slightly, from $-0.052$ to $-0.038$~eV, while the minima in the flat and curved varying-electron-mass models move to $+0.091$ and $+0.095$~eV, respectively. Along each profile with SH0ES, increasing the effective mass toward positive values improves the fit to the calibrated supernovae and worsens the fit to the primary CMB. In EDE, moving from zero effective mass to approximately $+0.10$~eV increases the high-multipole CMB $\chi^2$ by $6.45$, outweighing the $1.81$ decrease in the calibrated supernova $\chi^2$. In the flat and curved varying-electron-mass models, the corresponding CMB penalty is considerably smaller ($2.07$ and $1.72$, respectively) and is offset by the improvement in the supernova fit.

In Fig.~\ref{fig:2D}, we show how the effective neutrino mass correlates with the parameter that raises $H_0$ in each model. In both varying-electron-mass models, the effective neutrino mass is strongly and positively correlated with $m_e^{\rm rec}/m_e^{\rm today}$.\footnote{A similar correlation is also found in analyses restricted to positive masses (see Refs.~\cite{Sekiguchi:2020igz,Khalife:2023qbu,Baryakhtar:2024rky,Loverde:2024nfi,Toda:2024uff,Weiner:2026sfm}).} The SH0ES calibration favors a larger electron mass at recombination and shifts the fit along this correlation toward larger neutrino masses. In EDE, adding SH0ES favors a nonzero EDE fraction $f_{\rm EDE}\simeq0.10$ but leaves the neutrino mass posterior largely unchanged. 

Figure~\ref{fig:CMB_scales} gives a physical interpretation of these correlations. We compare the CMB scales in the fits with SH0ES at zero effective neutrino mass and at $\sum m_{\nu}^{\rm eff}\sim+0.10$~eV. In all three models, the acoustic angle $\theta_s=r_s(z_*)/D_M(z_*)$ changes by less than $0.004\%$. At fixed $\theta_s$, the angular diffusion scale satisfies
\begin{equation}
\theta_{\rm diff}
= \frac{1/k_D(z_*)}{D_M(z_*)}
= \theta_s\,\frac{1/k_D(z_*)}{r_s(z_*)}.
\end{equation}
The distance $D_M(z_*)$ can therefore preserve both angles only if the sound horizon $r_s(z_*)$ and the photon diffusion length $1/k_D(z_*)$ change by the same fraction. In the tight-coupling approximation, these scales satisfy~\cite{Hu:1995en,Hu:1996mn,Sekiguchi:2020teg}
\begin{align}
r_s(z_*) &= \int_0^{\eta_*} c_s\,d\eta, \label{eq:rs}\\
\frac{1}{k_D^2(z_*)} &= \frac{1}{6}\int_0^{\eta_*} \lambda_\gamma
\frac{R^2+\tfrac{16}{15}(1+R)}{(1+R)^2}\,d\eta, \label{eq:kd}
\end{align}
where $\eta_*$ is the conformal time at last scattering, $R=3\rho_b/(4\rho_\gamma)$, $c_s=c/\sqrt{3(1+R)}$ is the sound speed of the photon-baryon fluid, and $\lambda_\gamma=(a n_e\sigma_T)^{-1}$ is the comoving photon mean free path.

In the varying-electron-mass models, the larger electron mass favored at positive neutrino mass shifts last scattering to a redshift about $0.7\%$ higher. The baryon density $\omega_b$ increases by almost the same fraction, so $R_*\propto\omega_b/(1+z_*)$ changes by less than $0.12\%$ in both fits. Varying $m_e$ also changes the photon mean free path in Eq.~\eqref{eq:kd} through the Thomson cross section, $\sigma_T\propto m_e^{-2}$~\cite{Hart:2017ndk,Sekiguchi:2020teg,Baryakhtar:2024rky,Smith:2025zsg}. Along this direction, the sound horizon and the diffusion length both decrease by about $0.8\%$, keeping $\theta_{\rm diff}$ within about $0.01\%$ of its zero-mass value as $H_0$ increases and the calibrated supernova fit improves. In EDE, the positive-mass fit also favors a larger $f_{\rm EDE}$~\cite{Reeves:2022aoi}, which rises from $0.112$ to $0.135$, with little change in the redshift of last scattering. The faster expansion leaves less conformal time for sound waves to propagate, reducing the sound horizon in Eq.~\eqref{eq:rs} by $0.83\%$. For photon diffusion, Eq.~\eqref{eq:kd} gives $1/k_D(z_*)\propto\sqrt{\lambda_\gamma\,\eta_*}$ at fixed $R$ and $\lambda_\gamma$. The diffusion length falls by only $0.65\%$ in the fit, leaving $\theta_{\rm diff}$ larger by $0.17\%$, as shown in Fig.~\ref{fig:CMB_scales}. The acoustic peak spacing is therefore preserved, while the characteristic damping multipole $\ell_D\simeq 1/\theta_{\rm diff}$ shifts to lower $\ell$.

We also find that, in the varying-electron-mass models, the increase in $1+z_*$ largely compensates for the increase in the physical matter density $\omega_b+\omega_c$. The matter-to-photon density ratio at last scattering, $[(\rho_c+\rho_b)/\rho_\gamma]_*\propto(\omega_b+\omega_c)/(1+z_*)$, therefore changes about four times as much in EDE, where $z_*$ remains almost unchanged (see Fig.~\ref{fig:CMB_scales}). Both this ratio and the EDE fraction influence the evolution of gravitational potentials~\cite{Hu:1995en,Smith:2019ihp,Vagnozzi:2021gjh}.\footnote{For the fits compared in Fig.~\ref{fig:CMB_scales}, we find that the unlensed $C_\ell^{TT}/C_\ell^{EE}$ ratio (which is unchanged if damping suppresses both spectra by the same fraction) changes by roughly an order of magnitude more in EDE over $600\leq\ell<1000$, while the suppression of the lensing potential power spectrum at $\ell=200$ is about twice as large.} In EDE, changes in the relative amplitudes of temperature and polarization anisotropies and reduced lensing smoothing of the acoustic peaks contribute to the larger high-multipole CMB penalty that disfavors positive neutrino masses.

\begin{table}[t!]
\centering
\small
\renewcommand{\arraystretch}{1.25}
\begin{tabular*}{\columnwidth}{@{\extracolsep{\fill}}lcc@{}}
\hline\hline
Model & $Q$ & $T$ [$\sigma$] \\
\hline
$\Lambda$CDM                 & $29.76$ & $5.2$ \\
EDE                          & $14.67$ & $3.5$ \\
$\Lambda$CDM$+m_e$           &  $8.58$ & $2.6$ \\
$\Lambda$CDM$+m_e+\Omega_K$  &  $9.64$ & $2.8$ \\
\hline\hline
\end{tabular*}
\caption{Joint tension of the signed effective-mass posterior from
$\mathcal{D}$ with the SH0ES measurement $H_0=73\pm1$~km/s/Mpc
and the normal-ordering lower bound $\sum m_\nu\geq0.059$~eV.
$Q$ is the minimum squared Mahalanobis distance and $T$ is its
two-sided Gaussian-equivalent significance, evaluated using the
boundary distribution defined in Sec.~\ref{sec2}.}
\label{tab:joint_tension}
\end{table}

Finally, following the methodology described in Sec.~\ref{sec2}, we quantify the joint tension of the constraints from $\mathcal{D}$ with the SH0ES measurement and the lower mass bound from neutrino oscillations. As shown in Table~\ref{tab:joint_tension}, the Gaussian-equivalent joint tension decreases from $5.2\sigma$ in $\Lambda$CDM to $3.5\sigma$ in EDE, $2.6\sigma$ in $\Lambda$CDM$+m_e$, and $2.8\sigma$ when curvature is free. Of the three extensions, EDE gives the smallest discrepancy with SH0ES when only $H_0$ is considered.\footnote{For $H_0$ alone, we find Gaussian tensions of $2.8\sigma$ in EDE, $2.9\sigma$ in the flat varying-electron-mass model, and $3.1\sigma$ when curvature is free. These results agree well with the corresponding tensions of $2.7\sigma$, $3.2\sigma$, and $3.3\sigma$ reported in Table~III of Ref.~\cite{Schoneberg:2026vaf} for a free, positive neutrino mass.} Imposing the oscillation bound, however, increases $Q$ by $6.61$ in EDE and by only $0.02$ in either varying-electron-mass model. When $m_e$ varies, the same shift toward higher $H_0$ also brings the preferred neutrino mass close to the oscillation bound.

\section{Conclusion}\label{sec4}

Early dark energy and a varying electron mass at recombination yield comparable values of $H_0$ with the SH0ES calibration, yet their upper bounds on the physical neutrino mass sum differ by a factor of three.

In this work, we investigate whether the mechanism that raises $H_0$ can also shift the preferred effective neutrino mass from negative to positive values and restore agreement with oscillation experiments. We show that in EDE both the marginalized posterior and the profile likelihood peak below zero even after the SH0ES calibration is included, while in the varying-electron-mass models, adding SH0ES shifts both peaks to around $+0.10$~eV in both flat and curved geometries.

We trace this difference to how the CMB spectra respond to increasing effective neutrino mass. Both mechanisms preserve the angular size of the sound horizon, $\theta_s$. In the varying-electron-mass models, SH0ES favors a larger electron mass at recombination, shifting last scattering to higher redshift. The sound horizon and the photon diffusion length then shrink by almost the same fraction, so a shorter distance to last scattering preserves both angular scales. In EDE, positive neutrino masses favor a larger $f_{\rm EDE}$, and the faster expansion before recombination shortens the sound horizon more than the diffusion length. At fixed $\theta_s$, this shifts damping to lower multipoles. We also find that changes in the relative amplitudes of temperature and polarization anisotropies and reduced lensing smoothing of the acoustic peaks contribute to the poorer fit at high multipoles. The high-multipole CMB cost at positive mass outweighs the improvement in the calibrated supernova fit, leaving the preferred effective mass below zero.

Finally, we quantify the joint tension with the SH0ES measurement and the lower mass bound from neutrino oscillations. The Gaussian-equivalent joint tension decreases from $5.2\sigma$ in $\Lambda$CDM to $3.5\sigma$ in EDE and $2.6$--$2.8\sigma$ in the varying-electron-mass models. Of the three extensions, EDE comes closest to SH0ES in $H_0$ alone. When the electron mass varies, however, the same shift toward higher $H_0$ also favors larger neutrino masses, so imposing the oscillation bound carries little additional cost.

Overall, our results show that assessing the Hubble and neutrino mass tensions jointly can change which early-time solution best accommodates the data. Independent determinations of the absolute neutrino mass scale and the mass ordering could therefore help discriminate between the physical mechanisms proposed to alleviate the Hubble tension.

\textit{Note added.} The present work and Ref.~\cite{Cheng:2026prep} were conceived and initiated independently, before some members of the two teams began collaborating. Ref.~\cite{Cheng:2026prep} investigates whether a varying electron mass can simultaneously alleviate the Hubble and neutrino-mass tensions, exploring the role of spatial curvature and assessing the robustness of the evidence for a nonzero neutrino mass across different datasets and CMB likelihoods. Here we focus on the cosmological preference for negative effective neutrino masses. We compare varying-electron-mass models with EDE to understand why the SH0ES calibration reverses this preference only in the former. We also quantify the joint tension with the local measurement of $H_0$ and the lower mass bound from neutrino oscillations.

\section*{Acknowledgments}
W.G.~and J.S.~acknowledge support from National Aeronautics and Space Administration (NASA) under Grant No.~80NSSC24K0898.~E.D.V. is supported by a Royal Society Dorothy Hodgkin Research Fellowship.~X.Z. is supported by the National Natural Science Foundation of China (Grants Nos. 12533001 and 12473001), the National SKA Program of China (Grants Nos. 2022SKA0110200 and 2022SKA0110203), and the Programme of Introducing Talents of Discipline to Universities (Grant No. B16009).

\clearpage
\bibliography{main}

\newpage
\onecolumngrid
\makeatletter
\def\set@footnotewidth{\onecolumngrid}
\makeatother
\appendix 

\section{Late-time dark energy}\label{app:late_time}

\begin{figure}[htbp!]
\centering
\includegraphics[width=0.8\columnwidth]{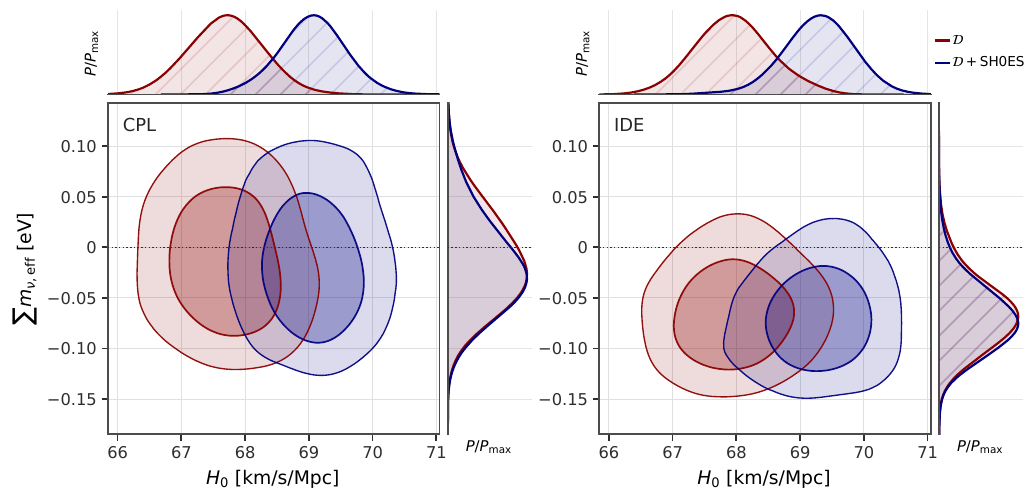}
\caption{One- and two-dimensional posteriors for $H_0$ and the effective neutrino mass in CPL (left) and IDE (right), with and without SH0ES.}
\label{fig:late_time_mass_hubble}
\end{figure}

We extend the comparison, considering a time-dependent CPL dark energy equation of state~\cite{Chevallier:2000qy,Linder:2002et}, $w(a)=w_0+w_a(1-a)$, and an IDE model in which dark energy has a fixed equation of state $w=-1$ and exchanges energy with cold dark matter with a dimensionless coupling $\beta$ defined by $Q=\beta H\rho_{\rm de}$~\cite{Li:2024qso}. Energy flows from cold dark matter to dark energy for $\beta>0$ and in the opposite direction for $\beta<0$. With SH0ES, the $95\%$ upper bound on the physical neutrino mass is $0.0960$~eV in CPL, compared with $0.0372$~eV in $\Lambda$CDM. In IDE, it remains below the NO minimum of $0.059$~eV (see Table~\ref{tab:late_time_mass}). When the effective mass can take either sign, adding SH0ES raises $H_0$ by about $1.3$~km/s/Mpc in both models, while the mean effective mass changes by less than $0.005$~eV and remains negative, as seen in Fig.~\ref{fig:late_time_mass_hubble}.

\begin{table*}[htpb!]
\centering
\renewcommand{\arraystretch}{1.3}
\begin{ruledtabular}
\begin{tabular}{lcccc}
 & \multicolumn{2}{c}{Physical mass $\Sigma=\sum m_\nu$} & \multicolumn{2}{c}{Effective mass $\Sigma=\sum m_\nu^{\rm eff}$} \\
\cline{2-3}\cline{4-5}
 & $\mathcal D$ & $\mathcal D+\mathrm{SH0ES}$ & $\mathcal D$ & $\mathcal D+\mathrm{SH0ES}$ \\
\hline
\multicolumn{5}{l}{\textbf{CPL}} \\
$\Sigma$ [eV] & $<0.0936$ & $<0.0960$ & $-0.014^{+0.044}_{-0.054}$ & $-0.018^{+0.040}_{-0.055}$ \\
$P(\Sigma>0.059\,\mathrm{eV})$ [\%] & $21.6$ & $20.0$ & $7.8$ & $7.1$ \\
$H_0$ [km/s/Mpc] & $67.68\pm0.61$ & $69.02\pm0.55$ & $67.70\pm0.59$ & $69.06\pm0.53$ \\
\hline
\multicolumn{5}{l}{\textbf{IDE}} \\
$\Sigma$ [eV] & $<0.0502$ & $<0.0506$ & $-0.065^{+0.031}_{-0.039}$ & $-0.070^{+0.030}_{-0.038}$ \\
$P(\Sigma>0.059\,\mathrm{eV})$ [\%] & $2.9$ & $2.8$ & $0.082$ & $0.035$ \\
$H_0$ [km/s/Mpc] & $68.00\pm0.59$ & $69.38\pm0.52$ & $67.95^{+0.56}_{-0.63}$ & $69.29\pm0.56$ \\
\end{tabular}
\end{ruledtabular}
\caption{Constraints on the physical mass $\Sigma=\sum m_\nu$ and the effective mass $\Sigma=\sum m_{\nu,\mathrm{eff}}$ from $\mathcal D$ with and without SH0ES. Mass limits are at $95\%$ and two-sided intervals at $68\%$. \label{tab:late_time_mass}}
\end{table*}

\end{document}